\documentclass[a4paper,fleqn]{cas-sc}

\usepackage[authoryear,longnamesfirst]{natbib}
\usepackage[utf8]{inputenc}
\usepackage{amsmath}
\usepackage{amssymb}
\usepackage{mathtools}
\usepackage{hyperref}
\usepackage{graphicx}
\usepackage{tabularx}
\usepackage{enumerate}
\usepackage{ragged2e}
\usepackage{float}
\usepackage{color,soul}
\usepackage{chngcntr}
\usepackage{caption}
\usepackage{subcaption}
\counterwithin{figure}{section}
\counterwithin{table}{section}
\usepackage{lscape}
\usepackage{wasysym}
\usepackage{upgreek}
\usepackage{rotating} 
\def\tsc#1{\csdef{#1}{\textsc{\lowercase{#1}}\xspace}}
\tsc{WGM}
\tsc{QE}
\tsc{EP}
\tsc{PMS}
\tsc{BEC}
\tsc{DE}

\begin{document}
\let\WriteBookmarks\relax
\def\floatpagepagefraction{1}
\def\textpagefraction{.001}

\shorttitle{Self-similarity and growth of non-linear MRTI --- Role of the density ratio}

\shortauthors{M. T. Kalluri}

\title [mode = title]{Self-similarity and growth of non-linear magnetic Rayleigh-Taylor instability --- Role of the density ratio}                  

\author{Manohar Teja Kalluri}[
orcid=https://orcid.org/0000-0002-5441-9224
]
\ead{manohartejakalluri25@gmail.com}
\credit{Conceptualization, Methodology, Software, Resources, Validation, Data curation, Formal analysis, Investigation, Visualization, Writing —original draft, review and editing, Funding acquisition}
\affiliation{organization={Department of Mathematics and Statistics, University of Exeter},
    addressline={Laver Building, 23 North Park Road}, 
    city={Exeter},
    postcode={EX4 4QE}, 
    country={The United Kingdom}}
\affiliation{organization={Universit\'e Paris Cit\'e, Institut de physique du globe de Paris, CNRS},
    addressline={1 Rue Jussieu}, 
    city={Paris},
    postcode={75005}, 
    country={France}}

    
\begin{abstract}
The ubiquitous magnetic Rayleigh-Taylor instability (MRTI) occurs when a high-density fluid ($\rho_h$) is superimposed over a low-density fluid ($\rho_l$) in the presence magnetic and gravitation fields. Depending on the system, the densities of the two fluids undergoing MRTI can occur vary widely. But, a systematic investigation on how the density ratio $\left( \frac{\rho_h}{\rho_l} {=} \frac{1+\mathcal{A}}{1-\mathcal{A}}, \mathcal{A} \text{ being the Atwood number}\right)$ effects the MRTI dynamics remains largely underexplored. Towards this, the study explores three-dimensional MRTI with horizontal uniform magnetic field at different Atwood number $\mathcal{A} \in [0.01-0.20]$. The magnetic field is imposed in three ways --- fixed Alfven velocity ($v_A {\approx} 0.034$), weak ($B_x {=} 5\% B_c$), and strong ($B_x {=} 25\% B_c$) magnetic field. We find that, at large Atwood number, mixing layer has increasing small-scale structures which increases the turbulent magnetic and kinetic energies and energy dissipation with $\mathcal{A}$. This increase in turbulent energy and it's dissipation decreases $\alpha_{mhd}$ with $\mathcal{A}$. Combining the results from this study with \cite{KALLURI2025}, we conject that $\alpha_{mhd}$ and other coefficients do not change drastically with Atwood number beyond $\mathcal{A} {=} 0.2$. To untangle the role of Atwood number, it is preferable to use a fixed field strength in terms of critical magnetic field than fixed Alfven velocity. 
\end{abstract}


\begin{highlights}
\item Investigated the role of Atwood number on the evolution and dynamics of magnetic Rayleigh-Taylor instability
\item We find that within Boussinesq limit non-linear growth constant ($\alpha_{mhd}$) decreases with increasing Atwood number
\item Increasing turbulent kinetic and magnetic energies and energy dissipation is responsible for decreasing $\alpha_{mhd}$
\item The present results, together with that of \cite{KALLURI2025} indicate that beyond Boussinesq regime $\alpha_{mhd}$ and other parameters remain approximately constant.
\end{highlights}


\maketitle

\section{Introduction} \label{sec:intro}
When a dense fluid (density $\rho_h$) is superimposed over a lighter fluid (density $\rho_l$) in the presence of gravitational and magnetic fields, a perturbation at the interface could mix the two fluids. This phenomenon is called the magnetic Rayleigh-Taylor instability (RTI) \citep{Rayleigh_1883, Taylor1950, kruskal1954some}, a fundamental instability occurring across a wide range of systems, particularly in astrophysical and fusion systems \citep{ZHOU2017_1, ZHOU2017_2, Zhou2024, Zhou_2024}.

The two key governing parameters of MRTI are magnetic field and the density ratio, $\frac{\rho_h}{\rho_l} = \frac{1+\mathcal{A}}{1-\mathcal{A}}, \mathcal{A}$ being the Atwood number. In the context of the magnetic fields, \cite{Chandrasekhar_1961} showed that the magnetic field suppresses the linear growth rate. But, in the non-linear regime, magnetic fields promote instability growth \citep{KALLURI2025} through formation of large-scale plumes, suppressing small-scale structures, lowering dissipation, and increasing Reynolds number. 
Focusing on the temporal evolution, \cite{KALLURI2025} showed that the MRTI is not always self-similar, but attains an eventual self-similarity as the influence of the initial imposed magnetic field decays (quadratically over time) relative to the other non-linear terms. For the analytical proof and numerical evidence readers are encouraged to see $\S$2 and figure 5.1 of \cite{KALLURI2025}. Further, in this eventual self-similar state, the mixing layer height ($h$) was proved to grow quadratically in time, but with linear coefficient dominating by an order of magnitude (see $\S$3 and figure 5.3(right) in \cite{KALLURI2025}). The mixing layer height equation follows
\begin{equation}
    h = \alpha_{mhd} \mathcal{A}g t^2 {+} 2 \sqrt{\alpha_{mhd} \mathcal{A} g h_0} t {+} h_0, \text{ where } \alpha_{mhd} (\mathcal{A}, B_0) = \frac{ C_{com} C_{gr}}{2 (1{+}C_{diss})(1{+}C_{ep}) (1{+}C_{aniso})}, 
    \label{eqn:h}
\end{equation}
where $\alpha_{mhd}$ is the non-linear growth constant. Equation \ref{eqn:h} looks similar to HD RTI case, but the magnetic field and fluid density changes the non-linear growth through :
\begin{enumerate}[i)]
    \item $C_{diss}$ is the ratio of energy dissipated ($\mathcal{D}_E$) to total turbulent energy $\left(C_{diss} {=} \frac{\mathcal{D}_E}{\left \langle \frac{1}{2} \rho u^2\right \rangle_V {+} \left \langle \frac{1}{2} b^2\right \rangle_V} \right)$, 
    \item $C_{ep}$ is the energy partition between TME and TKE $\left(C_{ep} = \left \langle \frac{1}{2} b^2 \right \rangle_V/\left \langle \frac{1}{2} \rho u^2 \right \rangle_V \right)$, 
    \item $C_{aniso}$ is the distribution of TKE among homogeneous and non-homogeneous components $\left(C_{aniso} = \frac{\left \langle \frac{1}{2} \rho u_x^2 + \frac{1}{2} \rho u_y^2 \right \rangle_V}{\left \langle \frac{1}{2} \rho u_z^2\right \rangle_V} \right)$, 
    \item $C_{gr}$ is the growth rate per unit vertical TKE $\left(C_{gr} = L_x L_y h \overline{\rho} (\partial_t h)^2/\left \langle \frac{1}{2} \rho u_z^2\right \rangle_V \right)$,  
    \item $C_{com}$ is the center of mass of the mixing layer $\left(C_{com} = \int_{V} \delta \rho g z \mathrm{d}V/L_x L_y h^2 \Delta \rho \right)$. 
\end{enumerate}

The $\alpha_{mhd}$ appears in mixing layer height, velocity ($u_{rms} \propto (\partial_t h)$) and energy ($u_{rms}^2$) estimates, making it an important parameter in RTI. In the self-similar state, typically $\alpha_{mhd}$ is calculated using $(\partial_t h)^2/8 \mathcal{A} g h$ (or $(\partial_t h)^2/4 \mathcal{A} g h$ for bubble or spike height). It is important to note that, since the $t^0$ coefficient is never zero and the influence of imposed magnetic field is never completely diminished, $\alpha_{mhd}$ is prone to have significant deviation about mean as seen in figure 5.7 of \cite{KALLURI2025}.  

Studies so far reported the variation of $\alpha_{mhd}$ with magnetic field strength, but without an explanation on why $\alpha_{mhd}$ is changing in a certain way. The formula of $\alpha_{mhd}$ derived by \cite{KALLURI2025} can help understand how and why $\alpha_{mhd}$ changes. Using the formula, \cite{KALLURI2025} reported that, for a fixed Atwood number $\mathcal{A} = 0.5$, $\alpha_{mhd}$ increases with magnetic field strength due to reduction of energy dissipation.

In this work, we focus on the other parameter that controls the RTI dynamics, the density ratio. The influence of density ratio is relatively well explored in HD case. \cite{Zhou_Cabot_2019} reported that asymmetry in mixing layer increases with Atwood number, with spikes (high density fluid penetrating into low density fluid) height higher than bubble (low density fluid penetrating into high density fluid) height. But \cite{Zhou_Cabot_2019} reported that the non-linear growth coefficient did not change with Atwood number. Physically the cases of varying Atwood number is equivalent to changing the buoyancy $\mathcal{A}g$. While the HD case is relative well-explored, the density ratio influence in the magnetic counterpart remains under-explored. Addressing this, we run a suite of numerical simulations surveying across both $\mathcal{A},$ and $ B_0$ parametric space for a more comprehensive understanding.

\section{Methodology} \label{sec:methodology}

We simulate MRTI in a 3D Cartesian domain of $L_1 {\times} L_2 {\times} L_3 {=}$ $ 4 {\times} 4 {\times} 6$ units $(x_1{:}[0, L_1],$ $ x_2{:}[0, L_2],$ $ x_3{:}[-\frac{L_3}{2}, \frac{L_3}{2}])$ with a resolution of $512 {\times} 512 {\times} 768$. The acceleration due to gravity is taken as 1. We set the $\rho_l$ to $1$ and vary Atwood number $\mathcal{A} \in [0.01-0.20]$ to get desired density ratio ($\rho_h/\rho_l$). We imposed uniform magnetic field in two ways: \\ \textit{(i)} At a fixed Alfven velocity $\left( v_A = \sqrt{2 B_0^2/(\rho_h+\rho_l)} \right)$ of $\approx 0.034$. \\ 
\textit{(ii)} In terms of critical magnetic field strength $B_c$, calculated as $\sqrt{\frac{(\rho_h - \rho_l)g}{2 k cos^2 \theta}}$ \citep{Chandrasekhar_1961}. Here, we consider the weak ($5 \% B_c$) and strong ($25 \%B_c$) magnetic field regimes. \\ 
Though explored previously, for comparison, we also run a limited HD RTI cases at $\mathcal{A} = 0.01, 0.05, 0.1$. In total, we simulate 21 3D MRTI cases, summarized in table \ref{tab:simulations}.


The numerical modelling is performed using the open-source psuedo-spectral code Dedalus \citep{Dedalus2020} to solve the following non-ideal MHD governing equations:
\begin{subequations}
    \begin{align}
        \partial_t \mathbf{u} - \frac{1}{Re} \left( \mathbf{\nabla}^2 \mathbf{u} + \frac{1}{3} \mathbf{\nabla}(\mathbf{\nabla} \cdot \mathbf{u}) \right) & = {-} (\mathbf{u} {\cdot} \mathbf{\nabla}) \mathbf{u} {-} \frac{1}{\rho} \mathbf{\nabla} p {-} \frac{\delta \rho}{\rho}\mathbf{g} {+} \frac{1}{\rho} (\mathbf{B} {\cdot}  \mathbf{\nabla}) \mathbf{B}, \label{MHDeqnNS} \\
        \partial_t \rho - \frac{1}{Re Sc} \mathbf{\nabla}^2 \rho & = {-} (\mathbf{u} {\cdot} \mathbf{\nabla}) \rho - \frac{1}{Re Sc} \frac{(\mathbf{\nabla} \rho)^2}{\rho} ,  \\
        \mathbf{\nabla} {\cdot}  \mathbf{u} & = -\frac{1}{Re Sc} \nabla \cdot \left(\frac{1}{\rho} \nabla\rho \right), \\
        \partial_t \mathbf{B} - \frac{1}{Re Pr} \mathbf{\nabla}^2 \mathbf{B} {-} c_p^2 \mathbf{\nabla}(\mathbf{\nabla} {\cdot} \mathbf{B}) & = (\mathbf{B} {\cdot} \mathbf{\nabla}) \mathbf{u} {-} (\mathbf{u} {\cdot} \mathbf{\nabla}) \mathbf{B} {-} \mathbf{B} (\mathbf{\nabla} {\cdot} \mathbf{u}) .
    \end{align}
    \label{MHDeqns_1}
\end{subequations}
The fluctuating pressure ($p$) includes both fluid and magnetic pressures. The Schmidt number ($Sc$) is defined as the ratio of fluid viscosity to mass diffusivity. The Prandtl number ($Pr$) is defined as the ratio of fluid viscosity to magnetic diffusivity. Reynolds number $(Re), Pr,$ and $Sc$ are set to $10^{4}, 1, 1$ respectively. The $\mathbf{\nabla} {\cdot}  \mathbf{B} = 0$ condition is ensured through the divergence cleaning term ($c_p^2 \mathbf{\nabla}(\mathbf{\nabla}.\mathbf{B})$), $c_p = 10$. The initial density profile,
\begin{equation}
    \rho = 1 {-} \frac{(\rho_h {-} \rho_l)}{2} \left[ \tanh{\left(\frac{x_3 {-} 0.45 L_3}{0.05} \right)} {+} 1 \right] {+} \frac{(\rho_h {-} \rho_l)}{2} \left[ \tanh{\left(\frac{x_3}{0.05} \right)} {+} 1 \right], 
    \label{rho_profile}
\end{equation}
yields two interfaces. One at $x_3 = 0$, where density transitions from low to high and RTI occurs. At the other interface at $x_3 = 2.7$, density transitions from high to low (see figure \ref{fig:rhocontour}) facilitating periodicity along $x_3$ and acting as the marker for the boundary effects. For a detailed methodology, see \cite{KALLURI2025}.

\begin{table}
    \centering
    \resizebox{\textwidth}{!}{
    \begin{tabular}{ | c || c | c | c | c | c | c || c | c | c | c | c | c ||} 
    \hline
    Case & $\mathcal{A} g$ & $\rho_l$ & ${\approx} \rho_h $ & ${\approx} B_c$ & $B_x$ & $\% B_c$ & $\alpha_{mhd}$ & $C_{diss}$ & $C_{ep}$ & $C_{aniso}$ & $C_{gr}$ & $C_{com} (\times 10^{-1})$   \\
    \hline
    \hline
    \multirow{3}{2.5em}{Fixed $v_A$} 
    & 0.01 & 1 & 1.02 & 0.100 & 0.035 & 35.35 & 0.092 $\pm$  0.009  & 0.003 $\pm$  0.003 & 0.359 $\pm$  0.037 & 0.40 $\pm$  0.004 &  9.32 $\pm$  0.68 & 0.27 $\pm$  0.01 \\ 
    & 0.025 & 1 & 1.05 & 0.158 & 0.035 & 22.37 & 0.053 $\pm$  0.01 & 0.029 $\pm$  0.0 & 0.423 $\pm$  0.008 & 0.38 $\pm$  0.015 & 5.75 $\pm$  0.99  & 0.28 $\pm$  0.0  \\ 
    & 0.05 & 1 & 1.105 & 0.229 & 0.035 & 15.44 & 0.039 $\pm$  0.004 & 0.056 $\pm$  0.001 & 0.496 $\pm$  0.032 & 0.34 $\pm$  0.005 & 4.63 $\pm$  0.67  & 0.27 $\pm$  0.01 \\ 
    & 0.075 & 1 & 1.16 & 0.285 & 0.035 & 12.40 & 0.056 $\pm$  0.019 & 0.073 $\pm$  0.003 & 0.521 $\pm$  0.005 & 0.30 $\pm$  0.003 & 7.73 $\pm$  2.69  & 0.22 $\pm$  0.01  \\ 
    & 0.1 & 1 & 1.22 & 0.333 & 0.035 & 10.62 & 0.057 $\pm$  0.012 & 0.161 $\pm$  0.005 & 0.484 $\pm$  0.004 & 0.28 $\pm$  0.009 & 6.95 $\pm$  1.62  & 0.27 $\pm$  0.01 \\ 
    & 0.2 & 1 & 1.5 & 0.5 & 0.035 & 7.07 & 0.043 $\pm$  0.008 & 0.246 $\pm$  0.012 & 0.38 $\pm$  0.006 & 0.30 $\pm$  0.008 & 5.1 $\pm$  1.01  & 0.2 $\pm$  0.01  \\ 
    \hline
    \hline
    \multirow{3}{2.5em}{$B_x = 5\% B_c$} 
    & 0.01 & 1 & 1.02 & 0.100 & 0.005 & 5 & 0.036 $\pm$  0.01 &  0.02 $\pm$  0.006 & 0.137 $\pm$  0.008 & 0.35 $\pm$  0.028 & 3.47 $\pm$  0.92  & 0.3 $\pm$  0.02  \\ 
    & 0.025 & 1 & 1.05 & 0.158 & 0.008 & 5 & 0.047 $\pm$  0.015 & 0.048 $\pm$  0.005 & 0.181 $\pm$  0.006 & 0.36 $\pm$  0.023 & 5.8 $\pm$  1.57  & 0.25 $\pm$  0.01 \\ 
    & 0.05 & 1 & 1.10 & 0.229 & 0.012 & 5 & 0.029 $\pm$  0.006 & 0.07 $\pm$  0.007 & 0.217 $\pm$  0.004 & 0.37 $\pm$  0.031 & 3.23 $\pm$  0.69  & 0.28 $\pm$  0.01 \\ 
    & 0.075 & 1 & 1.16 & 0.285 & 0.014 & 5 & 0.032 $\pm$  0.009 & 0.087 $\pm$  0.006 & 0.233 $\pm$  0.002 & 0.36 $\pm$  0.014 & 3.64 $\pm$  1.10  & 0.27 $\pm$  0.02 \\ 
    & 0.1 & 1 & 1.22 & 0.333 & 0.017 & 5 & 0.029 $\pm$  0.005 & 0.188 $\pm$  0.011 & 0.245 $\pm$  0.002 & 0.37 $\pm$  0.018 & 3.44 $\pm$  0.58  & 0.25 $\pm$  0.01   \\ 
    & 0.2 & 1 & 1.5 & 0.5 & 0.025 & 5 & 0.029 $\pm$  0.008 & 0.277 $\pm$  0.023 & 0.3 $\pm$  0.009 & 0.36 $\pm$  0.018 & 3.65 $\pm$  0.91  & 0.21 $\pm$  0.01  \\
    & 0.5 & 1 & 3.0 & 0.707 & 0.035 & 5 & $\approx 0.0262$ & 0.795 & 0.23 & 0.36 & $\approx 10$ & $\approx 0.385$  \\
    \hline
    \hline
    \multirow{3}{2.5em}{$B_x = 25\% B_c$} 
    & 0.01 & 1 & 1.02 & 0.100 & 0.025 & 25 & 0.062 $\pm$  0.006 & 0.005 $\pm$  0.004 & 0.341 $\pm$  0.042 & 0.39 $\pm$  0.028 & 6.17 $\pm$  0.68  & 0.28 $\pm$  0.01  \\ 
    & 0.025 & 1 & 1.05 & 0.158 & 0.040 & 25 & 0.058 $\pm$  0.019 & 0.024 $\pm$  0.001 & 0.451 $\pm$  0.029 & 0.39 $\pm$  0.026 & 6.12 $\pm$  1.97  & 0.29 $\pm$  0.01  \\ 
    & 0.05 & 1 & 1.10 & 0.229 & 0.057 & 25 & 0.058 $\pm$  0.01 & 0.042 $\pm$  0.0 & 0.52 $\pm$  0.023 & 0.41 $\pm$  0.022 & 7.62 $\pm$  1.37  & 0.25 $\pm$  0.01    \\ 
    & 0.075 & 1 & 1.16 & 0.285 & 0.071 & 25 & 0.046 $\pm$  0.005 & 0.067 $\pm$  0.0 & 0.506 $\pm$  0.007 & 0.44 $\pm$  0.007 & 5.79 $\pm$  0.56  & 0.26 $\pm$  0.0   \\ 
    & 0.1 & 1 & 1.22 & 0.333 & 0.083 & 25 & 0.053 $\pm$  0.008 & 0.08 $\pm$  0.0 & 0.493 $\pm$  0.003 & 0.45 $\pm$  0.003 & 7.46 $\pm$  0.67  & 0.24 $\pm$  0.0  \\ 
    & 0.2 & 1 & 1.5 & 0.5 & 0.125 & 25 & 0.049 $\pm$  0.013 & 0.079 $\pm$  0.001 & 0.54 $\pm$  0.013 & 0.42 $\pm$  0.021 & 6.52 $\pm$  1.47  & 0.2 $\pm$  0.01   \\
    & 0.5 & 1 & 1.5 & 0.707 & 0.177 & 25 & $\approx 0.0447$ & 0.511 & 0.58 & 0.35 &  $\approx 18$ & $\approx 0.385$   \\
    \hline
    \hline
    \multirow{3}{2.5em}{HD, $B_x {=} 0$} 
    & 0.01 & 1 & 1.02 & - & - & - & 0.036 $\pm$  0.01 &  0.02 $\pm$  0.006 & 0 $\pm$  0 & 0.44 $\pm$  0.041 & 3.62 $\pm$  0.86 & 0.27 $\pm$  0.01 \\ 
    & 0.05 & 1 &  1.10 & - & - & - &  0.025 $\pm$  0.005 & 0.175 $\pm$  0.014 & 0 $\pm$  0 & 0.57 $\pm$  0.04 & 3.23 $\pm$  0.72 & 0.25 $\pm$  0.01  \\ 
    & 0.1 & 1 & 1.22 & - & - & - & 0.021 $\pm$  0.008 & 0.264 $\pm$  0.012 & 0 $\pm$  0 & 0.60 $\pm$  0.023 &  2.79 $\pm$  0.92 & 0.25 $\pm$  0.01  \\  
    & 0.5 & 1 & 1.22 & - & - & - & $\approx 0.0187 $ & 0.946 & 0  & 0.58 & $\approx 7.5$  & $\approx 0.385$  \\ 
    \hline
    \end{tabular}}
    \caption{Table summarizing different simulation cases and their corresponding simulation parameters. The $\mathcal{A} = 0.5$ values are taken from \cite{KALLURI2025}. $\rho_h$ is calculated as $\frac{1+\mathcal{A}}{1-\mathcal{A}}$. $g$ is taken as 1. $B_c$ is calculated as $\sqrt{\frac{\rho_h - \rho_l}{2}}$. The coefficients are presented as $a \pm b$ where $a$ is the mean and $b$ is the standard deviation. All values are rounded off to 3 decimal values. All the simulations have $512 \times 512 \times 768$ resolution.}
    \label{tab:simulations}
\end{table}

\section{Results from numerical simulations}\label{sec:results}

\subsection{Nature of the mixing layer}

\begin{figure}[t]
    \centering
    \includegraphics[width=\linewidth]{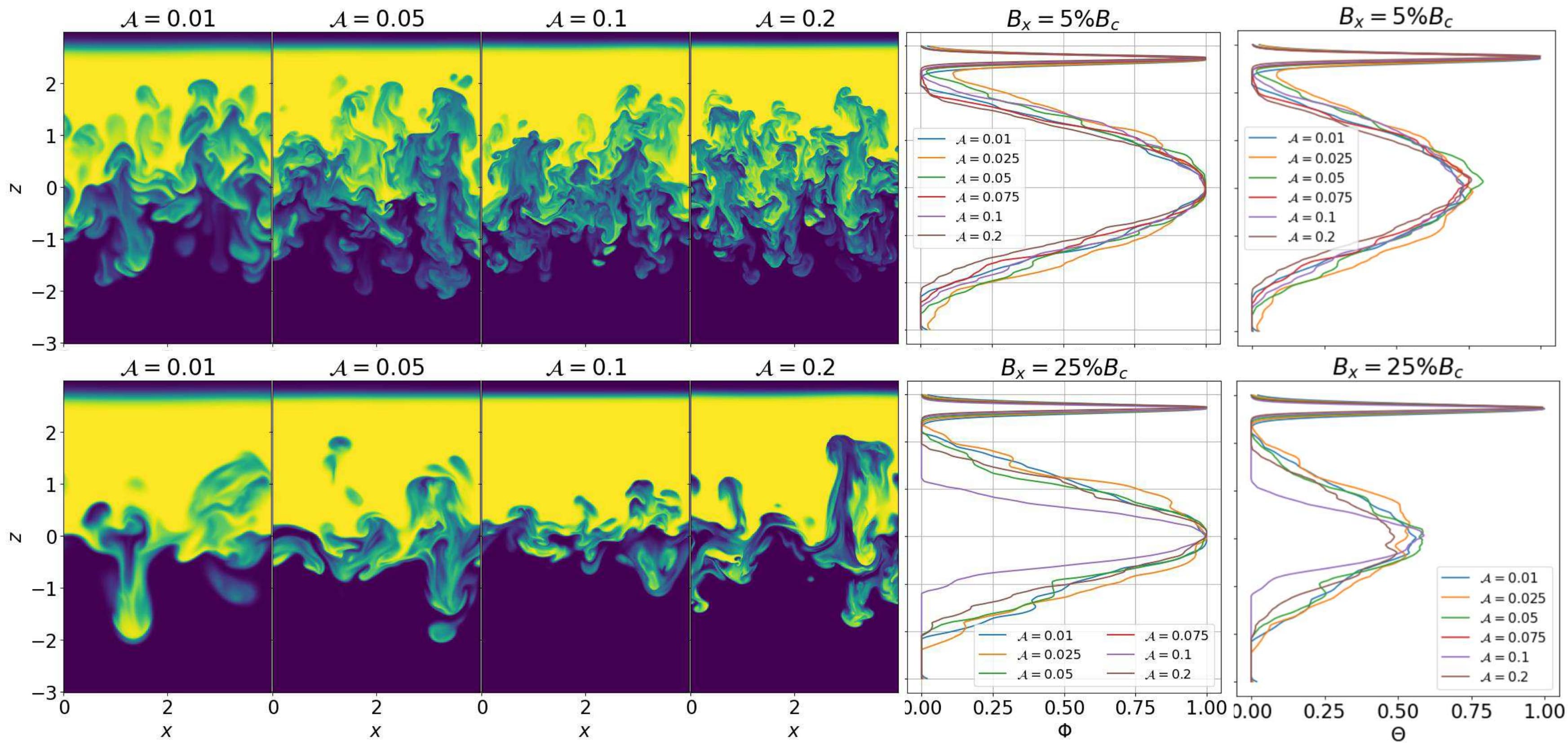}
    \caption{Instantaneous density contours of 3D MRTI for different Atwood number cases. The top and bottom panels correspond to the weak ($B_x = 5\% B_C$) and strong ($B_x = 25\% B_C$) field cases respectively. The contours show slices of the mid $y$-plane. The dark blue and yellow regions correspond to $\rho_h \left( =\frac{1+\mathcal{A}}{1-\mathcal{A}}\right)$ and $\rho_l (= 1)$ respectively, see table \ref{tab:simulations}. In the fifth and sixth columns we plot the $z$-variation of dispersion ($\Phi$) and mixing ($\Theta$) parameters for different $\mathcal{A}$ for both weak $5\%B_c$ (top panel) and strong $25\%B_c$ (bottom panel) field cases.}
    \label{fig:rhocontour}
\end{figure}

Starting with the nature of the mixing layer, figure \ref{fig:rhocontour} shows the mid-$y$ plane density contour at different Atwood number. The density contours of weak magnetic field case ($B_x = 5\% B_c$, top panel) show that at larger Atwood number, the mixing layer has more small-scale structures. The stronger magnetic field case ($B_x = 25\% B_c$, bottom panel) however does not exhibit any increasing small-scale structures with increasing Atwood number. This is due to the suppression of small scales by the magnetic field and hence the mixing layer is predominantly made of large-scale plumes.

In the fifth column of figure \ref{fig:rhocontour} we plot the $z$-variation of the dispersion parameter, $\Phi = 4 \left( \frac{\rho_h - \iint \rho  \mathrm{d}x \mathrm{d}y}{\rho_h - \rho_l} \right) \left( \frac{\iint \rho  \mathrm{d}x \mathrm{d}y - \rho_l}{\rho_h - \rho_l} \right)$ \citep{kalluri2026_2Dvs3D} for all Atwood number. $\Phi$ quantifies how efficiently the two fluids interpenetrate. When the two fluids are well dispersed, as long as equal proportional of $\rho_h$ and $\rho_l$ are achieved at a given $z$, the homogeneous average becomes $\left( \frac{\rho_h + \rho_l}{2} \right)$ and $\Phi$ attains 1 irrespective of the mixing. Plotting $\Phi$, we find that $\Phi$ is 1 only at the mid $z$-plane i.e., fluid is well dispersed only at mid-plane but remains poorly dispersed away from it. The dispersion profiles are approximately similar for all Atwood number cases and magnetic field strengths.

In the last sixth column of figure \ref{fig:rhocontour} we plot the $z$-variation of the mixing parameter, $\Theta = 4 \iint \left(\frac{ \rho  - \rho_l}{\rho_h - \rho_l} \right ) \left ( \frac{\rho_h - \rho}{\rho_h - \rho_l}  \right ) \mathrm{d}x \mathrm{d}y$ \citep{kalluri2026_2Dvs3D} for all Atwood number. The quantities $\left( \frac{ \rho  - \rho_l}{\rho_h - \rho_l} \right)$ and $\left( \frac{ \rho_h  - \rho}{\rho_h - \rho_l} \right)$ represent the volume fraction of high and low density fluid, respectively. Outside the mixing layer, where $\rho {=} \rho_h$ or $\rho_l$, $\Theta {=} 0$. In the mixing layer, $\rho$ lies between $\rho_h$ and $\rho_l$ and $\Theta {>} 0$. When the fluid is well mixed $\rho {=} \left( \frac{\rho_h {+} \rho_l}{2} \right)$, $\Theta {=} 1$. From the last column of figure \ref{fig:rhocontour} we find that the mixing parameter is approximately similar for all Atwood numbers. However, $\Theta$ changes with magnetic field, with weak magnetic field case exhibiting higher mixing than the strong field. The mixing parameter increases with magnetic field owing to more small-scale structures, which makes mixing more efficient.

\subsection{Non-linear evolution of the mixing layer}
\begin{figure}[t]
    \centering
    \includegraphics[width=\linewidth]{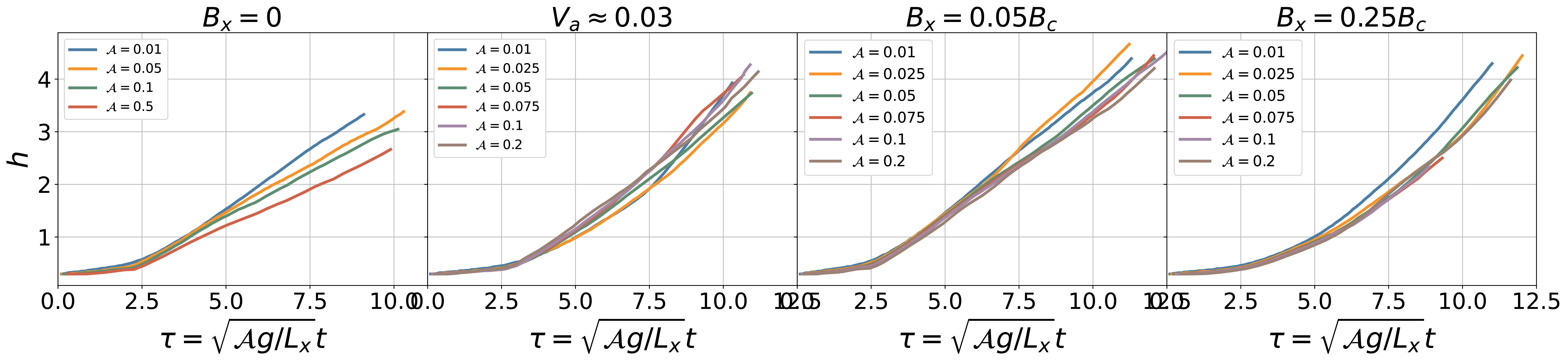}
    \caption{Temporal variation of mixing layer height for different magnetic field cases --- hydrodynamic, fixed Alfven velocity $v_A$, weak $(5\% B_c)$, and strong ($25 \% B_c$).}
    \label{fig:h_t}
\end{figure}

To understand the non-linear evolution the mixing layer height is calculated using the dispersion parameter $\Phi$. Choosing a threshold of $0.01$, we consider the region enclosed between $\Phi = 0.01$ on either sides of the interface ($\Phi = 1$) as the mixing layer. Plotting the mixing layer height over raw simulation time ($t$, not shown here), the lower Atwood number cases take longer time to attain a certain mixing layer height owing to lower buoyancy $(\mathcal{A}g)$. This feature is not visible when normalized time, $\tau = t \sqrt{\mathcal{A} g/L_x}$ is used, see figure \ref{fig:h_t}. For the HD case, the mixing layer height (at any given $\tau$) decreases with increasing Atwood number. 
For the magnetic field cases too, the mixing layer height reduces with Atwood number, but this variation is much smaller. 

\begin{figure}[t]
    \centering
    \includegraphics[width=\linewidth]{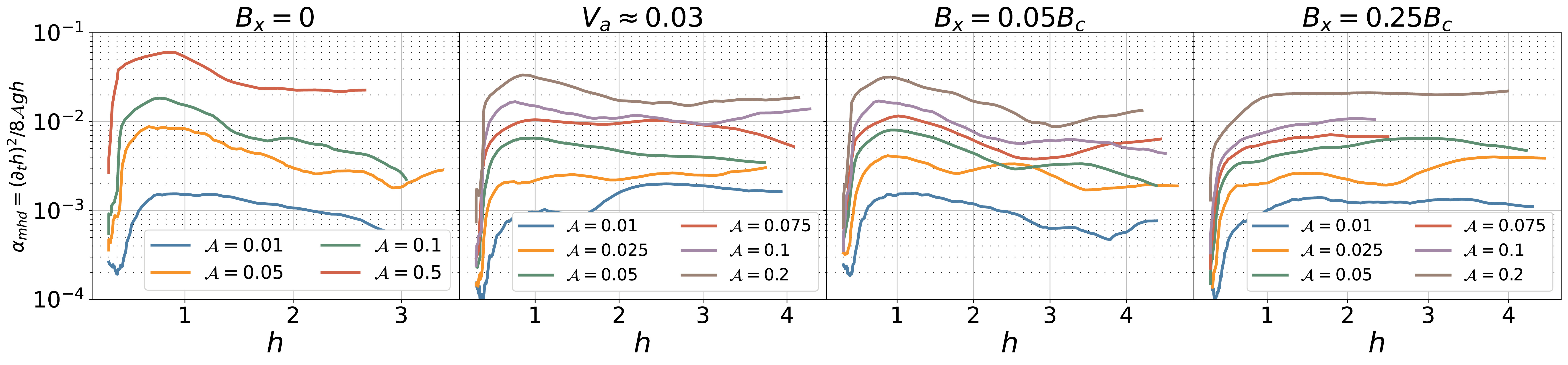}
    \caption{Variation of $\frac{(\partial_t h)^2}{8 \mathcal{A} g h}$ with $h$ for different Atwood and magnetic field cases.}
    \label{fig:selfsimilar}
\end{figure}

To mixing layer height profiles in figure \ref{fig:h_t} show quadratic growth. To confirm this, we plot the variation of $(\partial_t h)^2/8 \mathcal{A} g h$ with $h$, see figure \ref{fig:selfsimilar}. The approximate constant value achieved by $(\partial_t h)^2/8 \mathcal{A} g h$ confirms the quadratic growth of mixing layer. As discussed in the introduction, the profiles of $(\partial_t h)^2/8 \mathcal{A} g h$ may have variations due to the influence from $t^0$ term of the $\partial_t h$ equation ($2 \sqrt{\alpha_{mhd} \mathcal{A} g h_0} $) and the magnetic field. To further confirm that the system achieved self-similar state, the profiles of $C_{diss}, C_{ep},$ and $C_{aniso}$ were plotted with mixing layer height (not shown here) and ensured that they are approximately constant. All cases achieve approximate constant value for $h > 2.0$. Hence, to estimate the coefficients we sample the data from $h=2$ till the end of the simulation and obtain the mean and standard deviation of the coefficients and $\alpha_{mhd}$. 

\begin{figure}[t]
    \centering
    \includegraphics[width=0.32\linewidth]{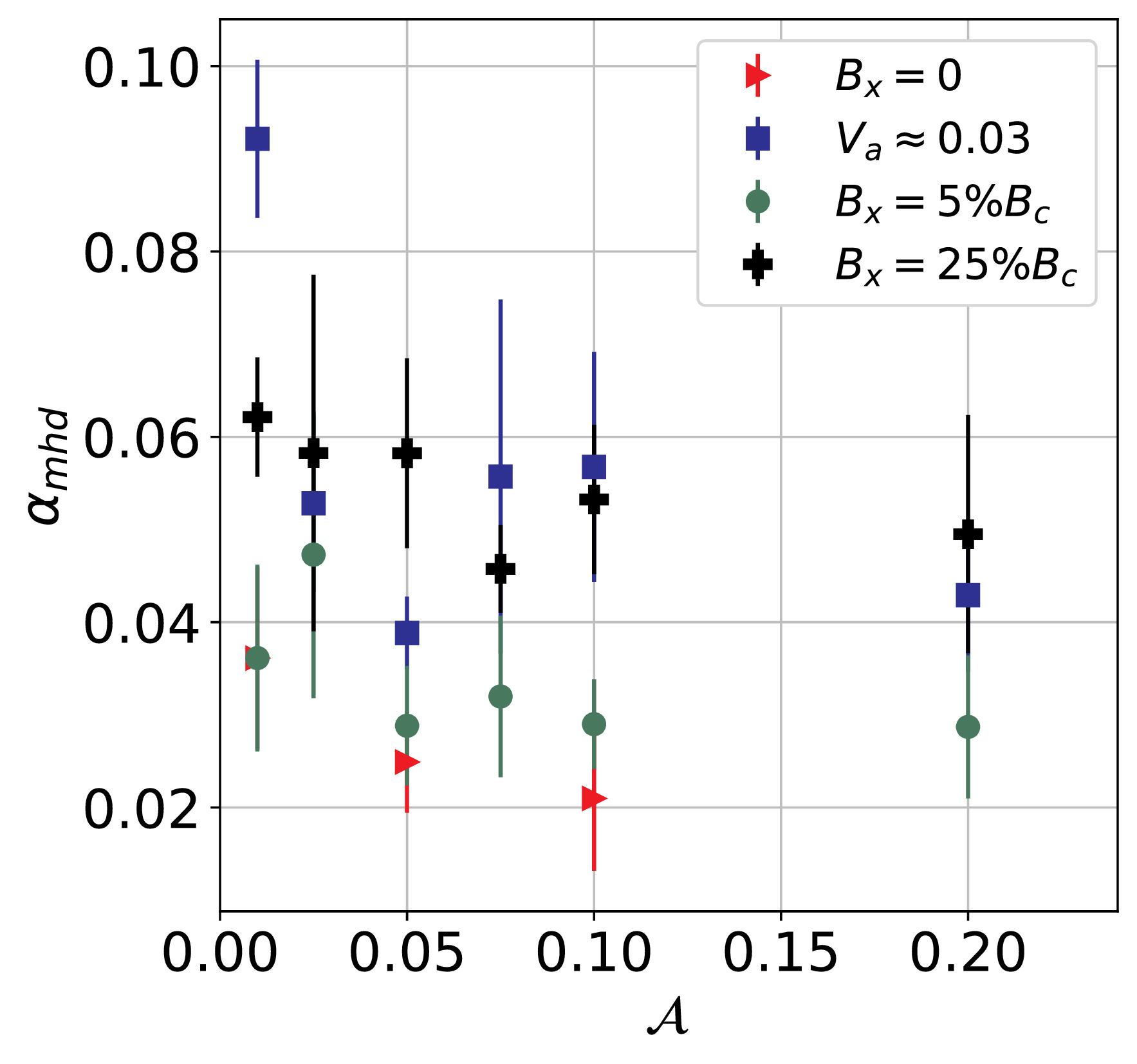}
    \includegraphics[width=0.32\linewidth]{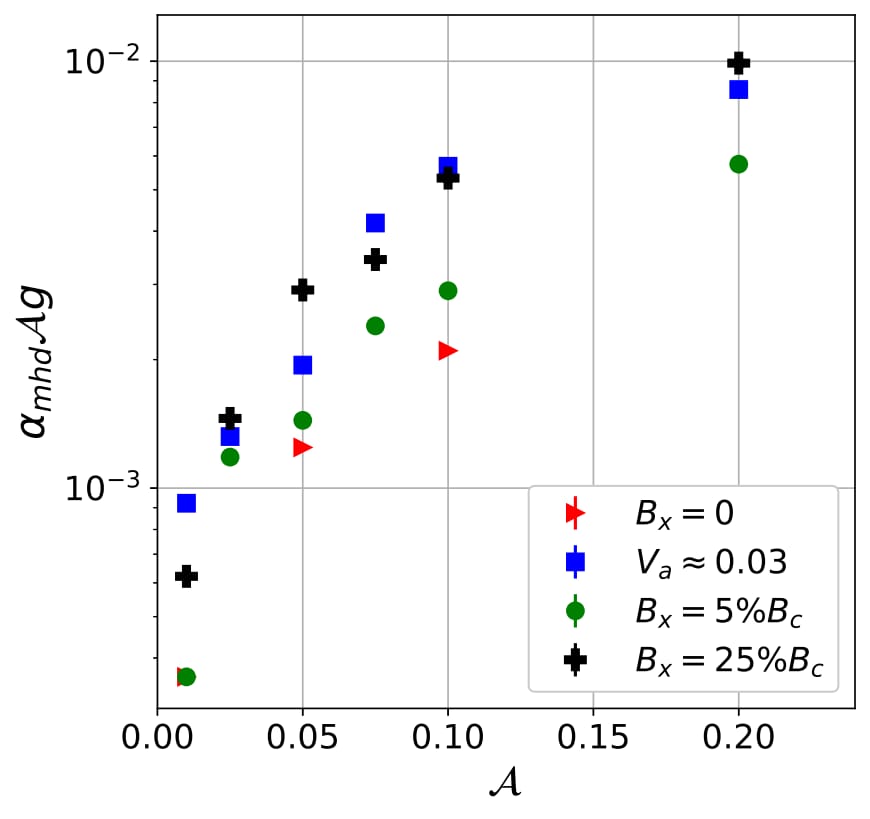}
    \includegraphics[width=0.32\linewidth]{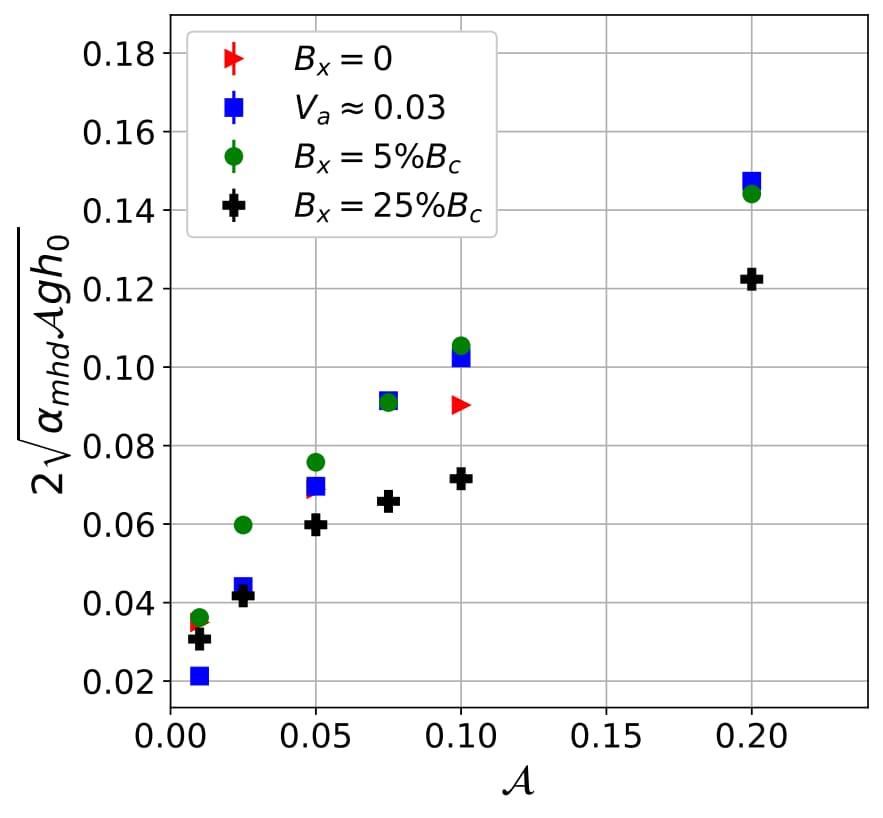}
    \caption{Variation of $\alpha_{mhd}$, $\alpha_{mhd} \mathcal{A} g$ ($t^2$ coefficient of $h$, equation \ref{eqn:h}), and $2 \sqrt{\alpha_{mhd} \mathcal{A} g h_0}$ ($t$ coefficient of $h$, equation \ref{eqn:h}) with Atwood number for different field cases.}
    \label{fig:alphamhd_A}
\end{figure}

In figure \ref{fig:alphamhd_A}(left) we plot the $\alpha_{mhd}$ values for different Atwood number and magnetic field cases. The $\alpha_{mhd}$ shown in figure \ref{fig:alphamhd_A} is calculated using $(\partial_t h)^2/8 \mathcal{A} g h$. The $\alpha_{mhd}$ values of HD RTI obtained in this study are in good agreement with previous studies at $\mathcal{A} = 0.01$ \citep{ristorcelli_clark_2004} and $\mathcal{A} = 0.05$ \citep{Morgan2017}. Both the HD and magnetic field cases show a trend of decreasing $\alpha_{mhd}$ with increasing buoyancy $\mathcal{A} g$. Combining the results in this study with \cite{KALLURI2025}'s  $\mathcal{A} = 0.5$ case, we see that $\alpha_{mhd}$ saturates beyond $\mathcal{A} = 0.2$. \cite{KALLURI2025} reported $\alpha_{mhd}$ to be $\approx 0.018$ for $ B_x = 0$; $\approx 0.026$ for $B_x = 5\% B_c$; and $ \approx 0.045$ for $B_x = 25\% B_c$. These values are close the corresponding $\mathcal{A}= 0.2$ cases. This tells that $\alpha_{mhd}$ reduces up to $\mathcal{A} = 0.2$ and then remains approximately constant. \cite{Zhou_Cabot_2019} also reported that $\alpha_{mhd}$ does not change with Atwood number $(\mathcal{A} > 0.2)$ for HD RTI. The present study proposes that $\alpha_{mhd}$ reduces with $\mathcal{A}$ upto $0.2$ and then remains same for both HD RTI and MRTI.

Comparing different magnetic field cases, MRTI show higher growth compared to the HD RTI, and the stronger field case ($B_x = 25\% B_c$) consistently has higher $\alpha_{mhd}$ than the weak field case ($B_x = 5\% B_c$). Using curve fitting the mixing layer height values to equation \ref{eqn:h}, we determine $h_0$. Calculating and plotting the coefficients of quadratic $\left( \alpha_{mhd} \mathcal{A} g \right)$ and linear $\left( 2 \sqrt{\alpha_{mhd} \mathcal{A} g h_0} \right)$ terms, we find that the coefficient of the quadratic term is much smaller compared to the linear term, see figure \ref{fig:alphamhd_A}(center), (right).

\subsection{Energy dynamics}

\begin{figure}[t]
    \centering
    \includegraphics[width=0.3\linewidth]{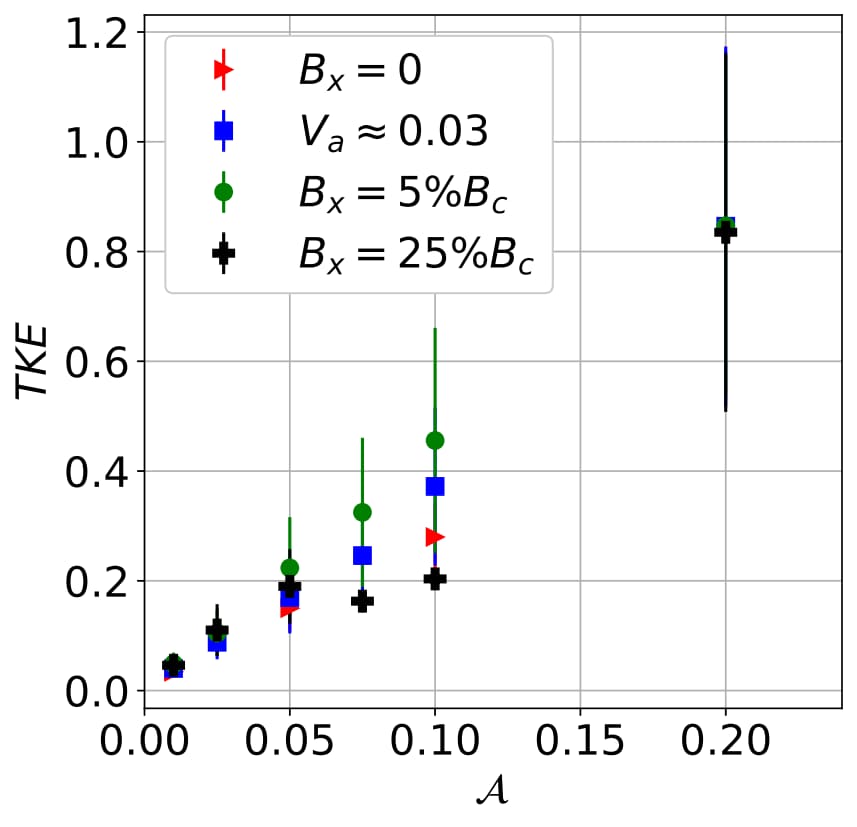}
    \includegraphics[width=0.3\linewidth]{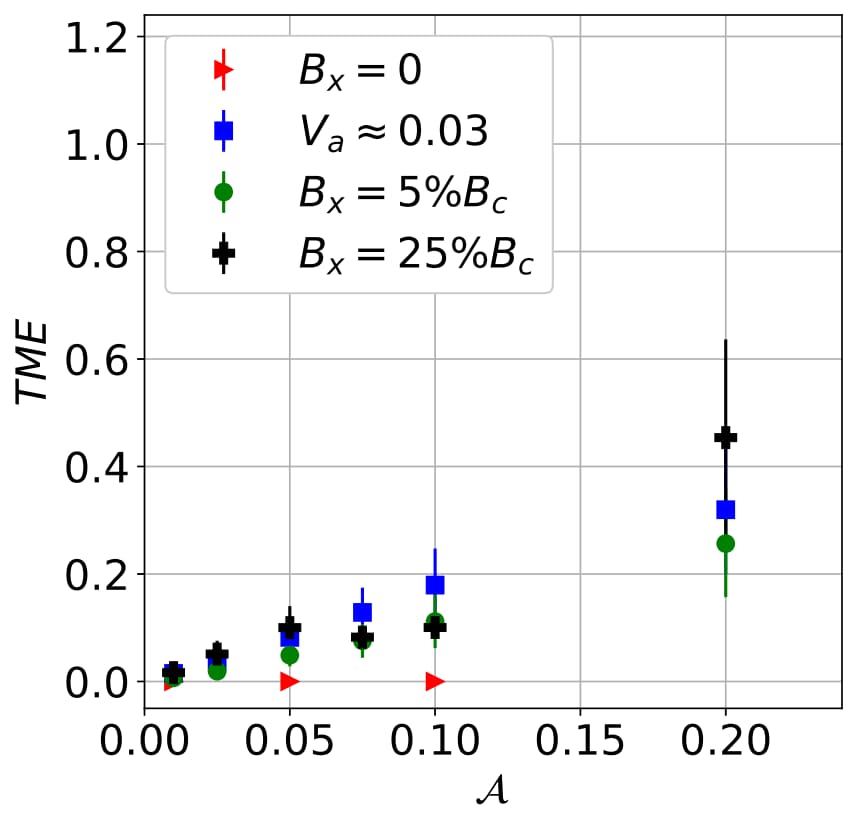}
    \caption{Variation of TKE and TME with Atwood number for different field cases.}
    \label{fig:TKE_TME_A}
\end{figure}

\begin{figure}[t]
    \centering
    \includegraphics[width=\linewidth]{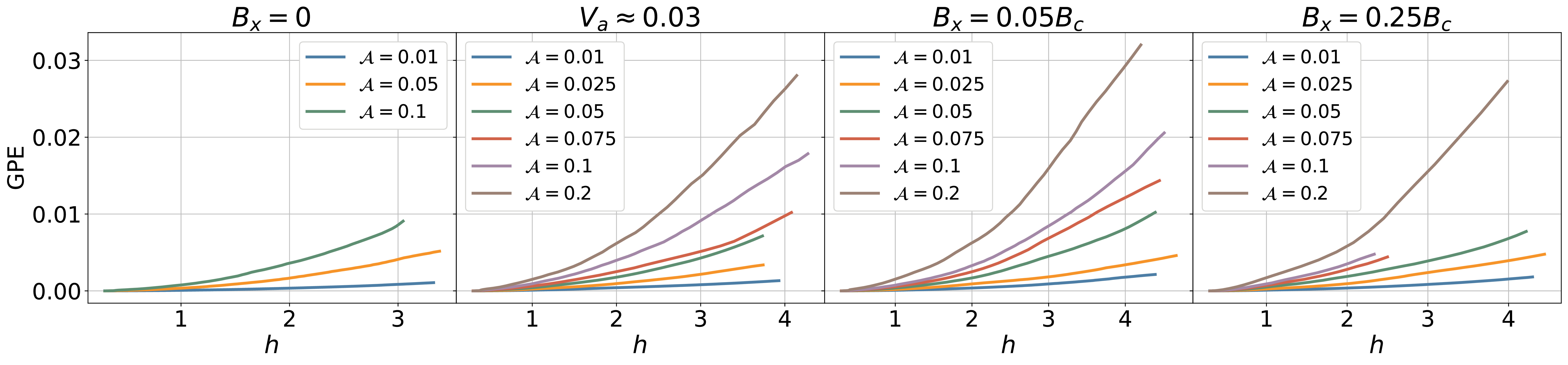}
    \caption{Variation of GPE with mixing layer height for different Atwood number and field strength cases.}
    \label{fig:GPE_h}
\end{figure}

Following the evolution, we will now focus on the energy dynamics.
The higher buoyancy at large Atwood number increases the released gravitational potential energy (GPE, calculated as $\int_V (\rho_0 - \rho) g z \mathrm{d}V$) as shown in figure \ref{fig:GPE_h}. Owing to higher GPE, the turbulent kinetic energy (TKE, calculated as $\int_V \frac{1}{2} \rho u_i u_i \mathrm{d}V$) increases with Atwood number, see figure \ref{fig:TKE_TME_A} (left). The availability of higher TKE and small scales allow magnetic field line bending at a wide range of scales and consequently increasing the turbulent magnetic energy (TME, calculated as $\int_V \frac{1}{2} b_i b_i \mathrm{d}V$) with  Atwood numbers, see figure \ref{fig:TKE_TME_A} (right).
\begin{figure}[t]
    \centering
    \includegraphics[width=0.32\linewidth]{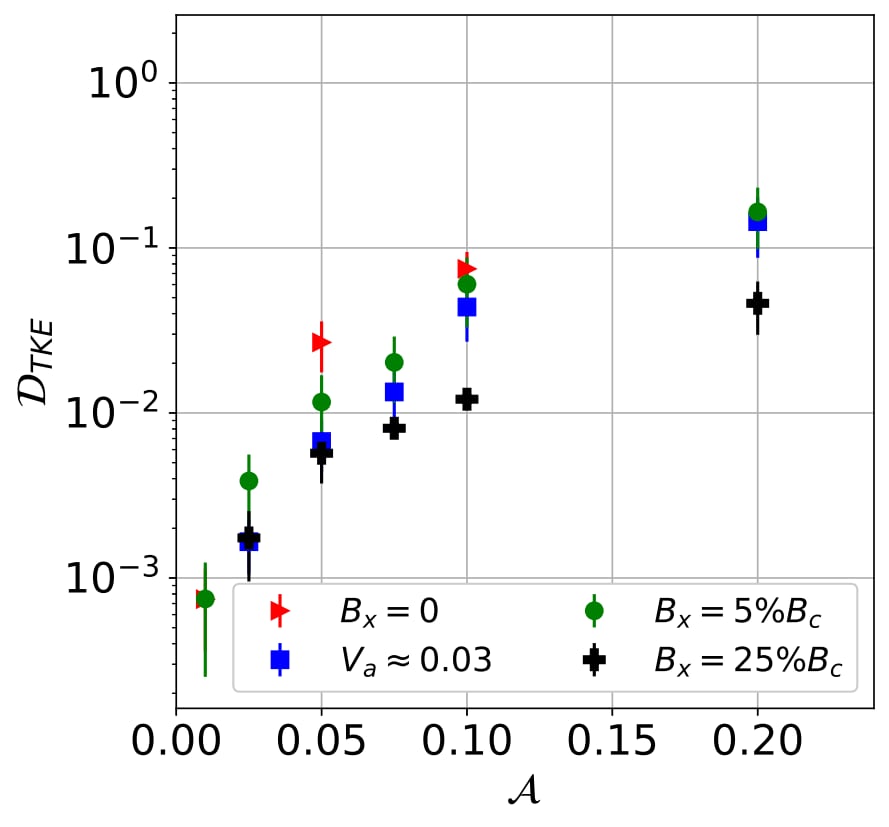}
    \includegraphics[width=0.32\linewidth]{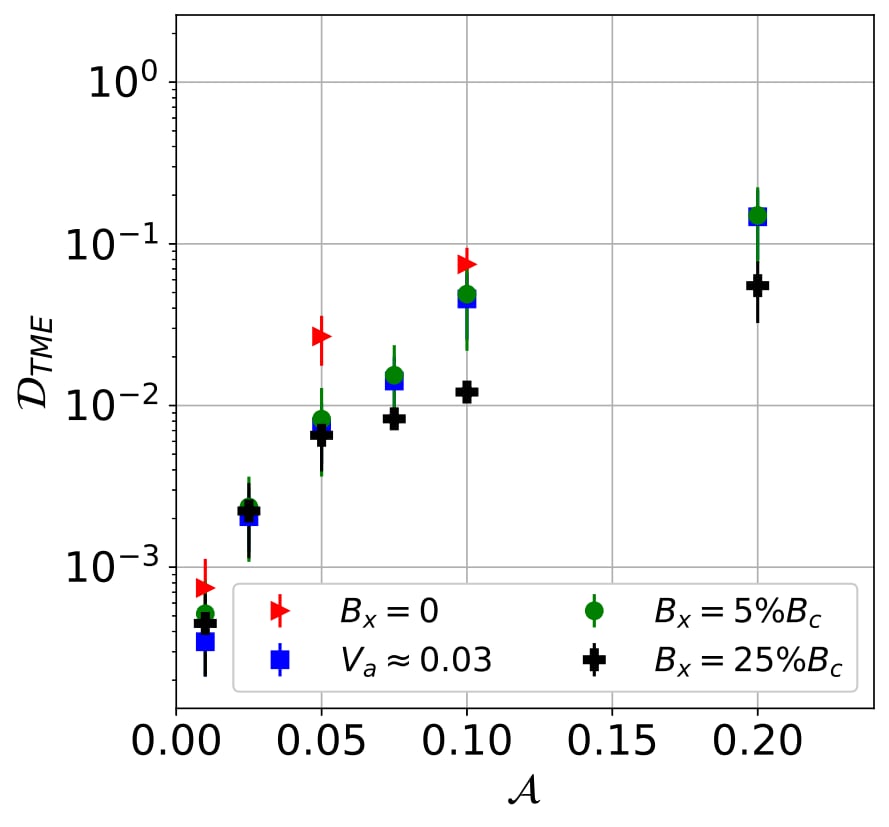}
    \caption{Variation of turbulent kinetic energy dissipation $\mathcal{D}_{TKE}$ and turbulent magnetic energy dissipation $\mathcal{D}_{TME}$ with Atwood number for different field cases.}
    \label{fig:Diss_A}
\end{figure}

The presence of small-scales also lead to higher turbulent kinetic and magnetic energy dissipation, see figures \ref{fig:Diss_A} (left) and (right). The energy dissipation ($\mathcal{D}_E$) is calculated as
\begin{equation}
    \mathcal{D}_E = \underbrace{\int_0^t \int_V \left[ \nu \rho (\partial_j u_i)^2 + (\nu + D) (\partial_j \rho) \left(\partial_j \frac{u_i u_i}{2} \right) \right] \mathrm{d}V  \mathrm{d}t}_\text{TKE dissipation $(\mathcal{D}_{TKE})$} + \underbrace{\int_0^t \int_V \eta (\partial_j b_i)^2 \mathrm{d}V \mathrm{d}t}_\text{TME dissipation $(\mathcal{D}_{TME})$}.
    \label{dissipation_formula}
\end{equation}
Comparing different magnetic field strengths, stronger magnetic field has lower dissipation since it suppresses small scales in the mixing layer. Since the magnetic fields are strongly coupled to fluid, the behaviour remains the same qualitatively and quantitatively for kinetic and magnetic energies.

\begin{figure}[t]
    \centering
    \includegraphics[width=0.32\linewidth]{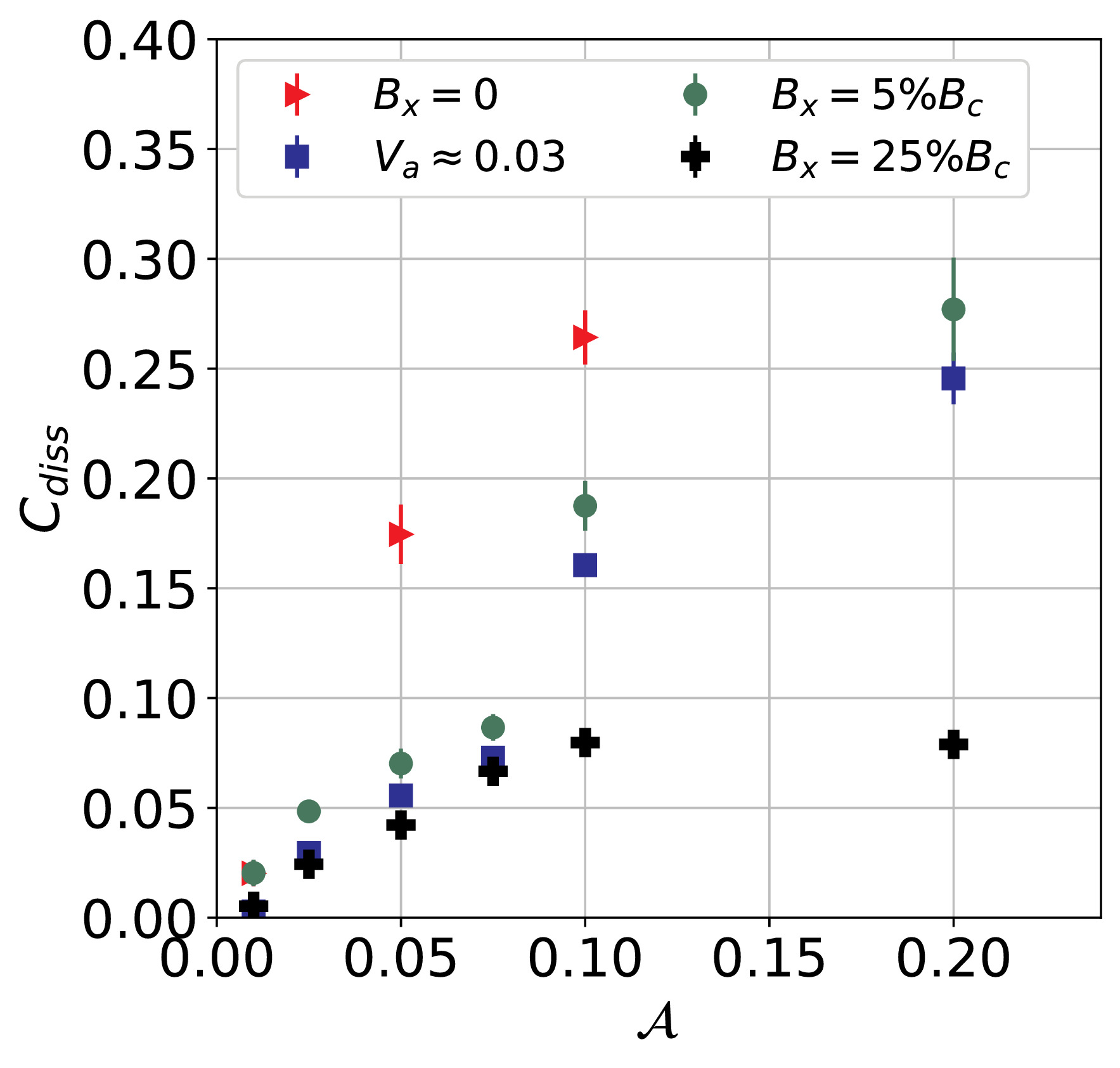}
    \includegraphics[width=0.32\linewidth]{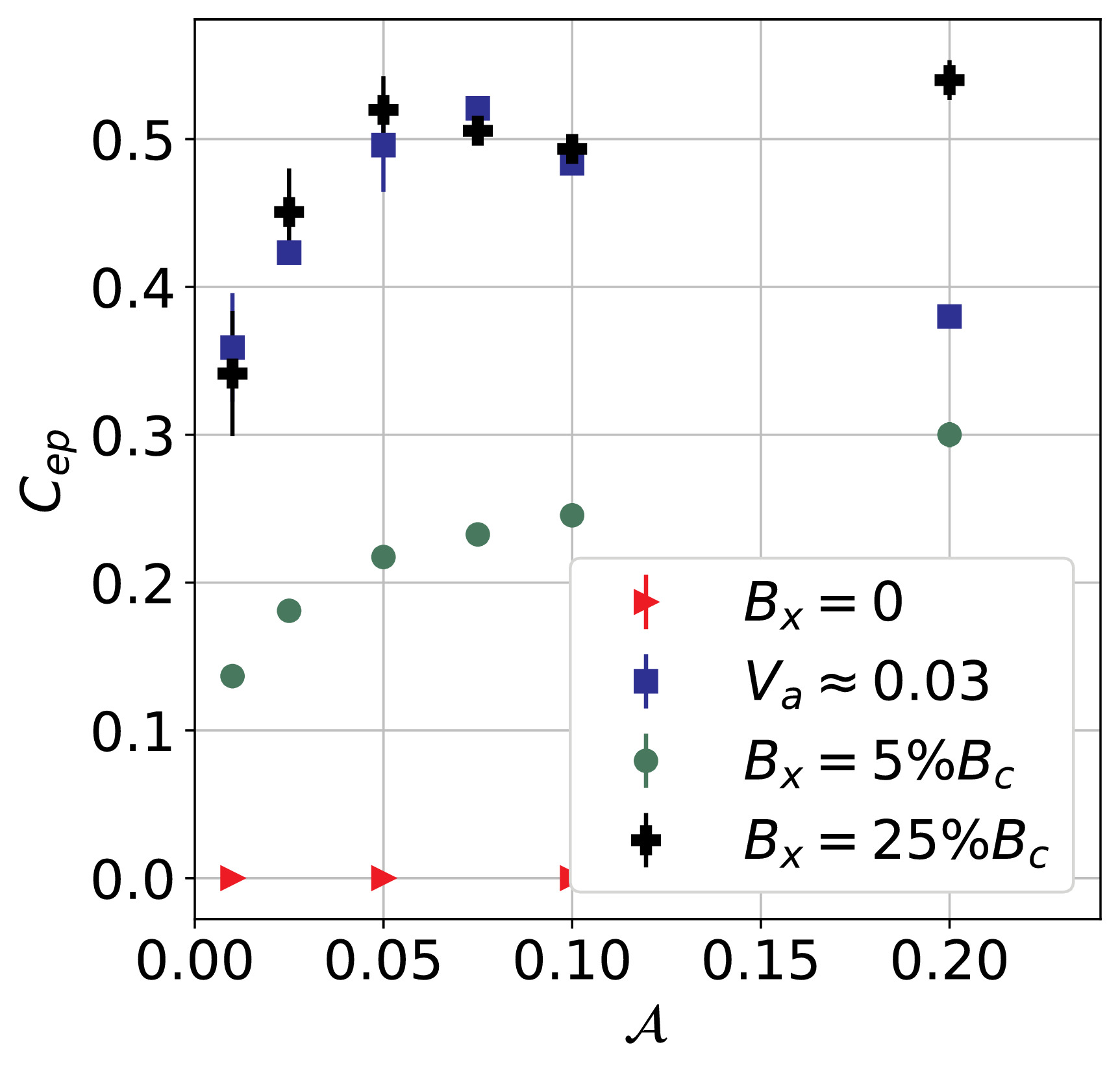}
    \caption{Variation of $C_{diss}$ and $C_{ep}$ with Atwood number for different field cases.}
    \label{fig:Cdiss_Cep_A}
\end{figure}
Having analysed the energy dissipation and turbulent energies, we can now focus on different coefficients in $\alpha_{mhd}$ to understand why $\alpha_{mhd}$ decrease with Atwood number. Starting with the dissipation coefficient, ratio of energy dissipation to total turbulent energy, we find that $C_{diss}$ increases with $\mathcal{A} g$, see figure \ref{fig:Cdiss_Cep_A} (left). Indeed both the energy dissipation and total turbulent energy (sum of TKE and TME) increase with Atwood number, but the change in the former is significantly higher than the latter, increasing the $C_{diss}$. Using \cite{KALLURI2025} data, $C_{diss}$ continues to increase beyond  $\mathcal{A}=0.2$. This is expected since higher $\mathcal{A}$ allows for formation of small-scales that enhance dissipation. 

Next we calculate the energy partition, $C_{ep}$, taking the ratio of TME and TKE. From figure \ref{fig:Cdiss_Cep_A}(right), in the weaker field strength case $(B_x = 5\% B_c)$, TME is much lower compared to TKE. The energy partition $(C_{ep})$ grows rapidly in the small Atwood number limit and seem to saturate as the Atwood number approaches Boussinesq limit ($\mathcal{A} \approx 0.2$) and beyond. Note that the $C_{ep}$ at $(\mathcal{A}, B_x) = (0.5, 5\% B_c)$ is $\approx 0.23$ \citep{KALLURI2025}, which is lower than $C_{ep} \approx 0.3$ from the present study at $\mathcal{A} = 0.2$. Thus the energy partition seem to decrease pushing the Atwood number further. 

\begin{figure}[t]
    \centering
    \includegraphics[width=0.32\linewidth]{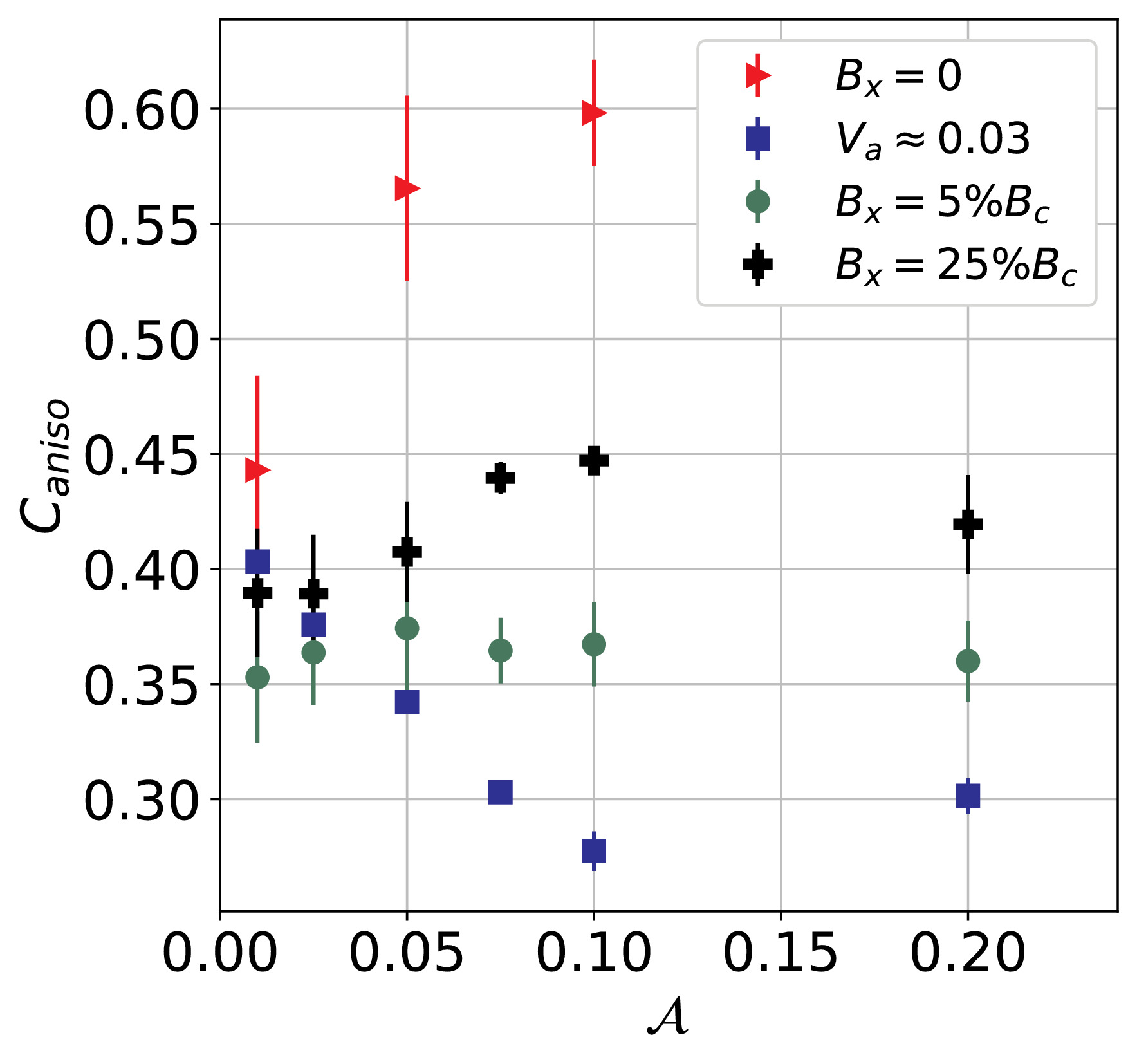}
    \includegraphics[width=0.31\linewidth]{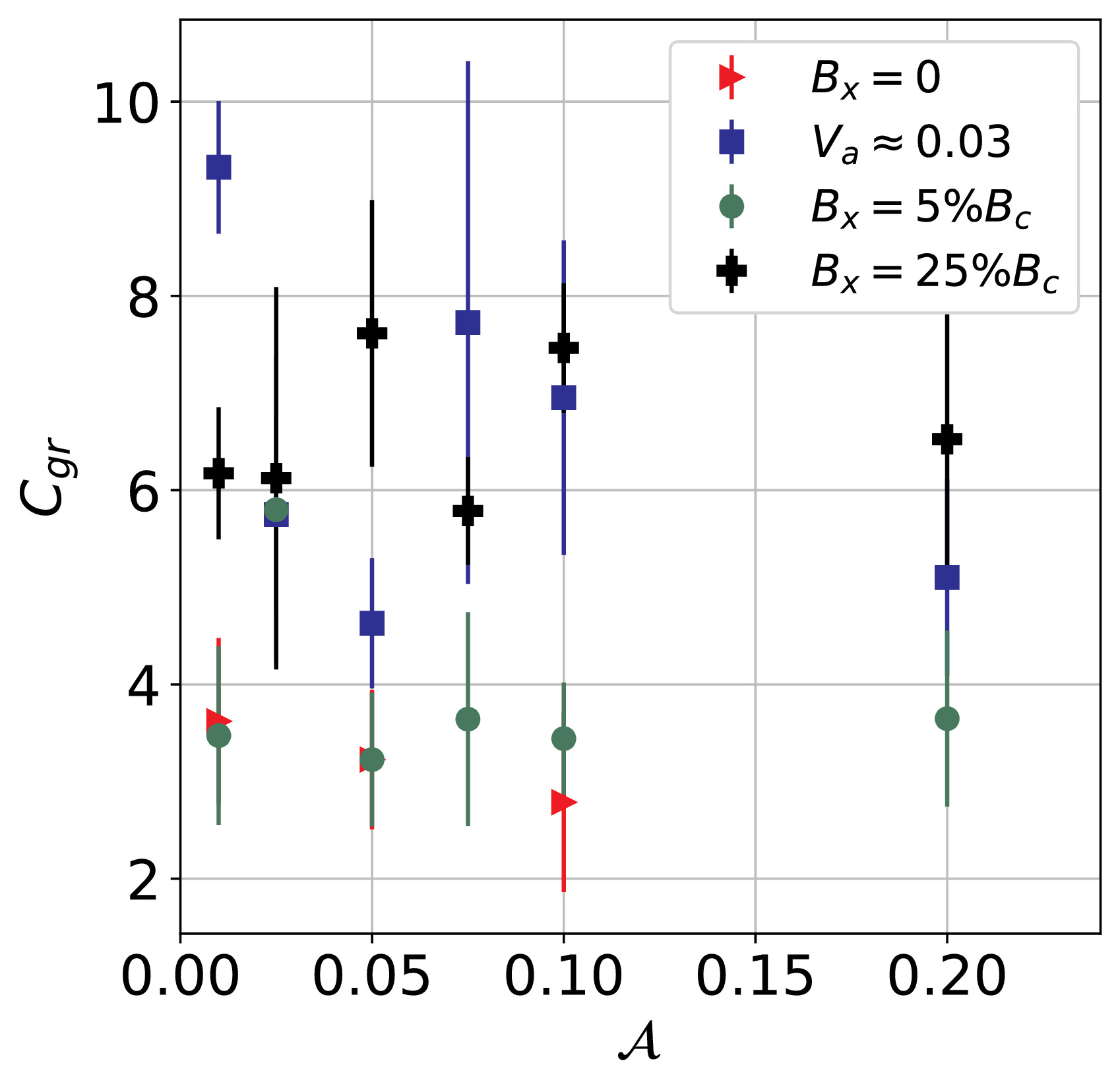}
    \includegraphics[width=0.32\linewidth]{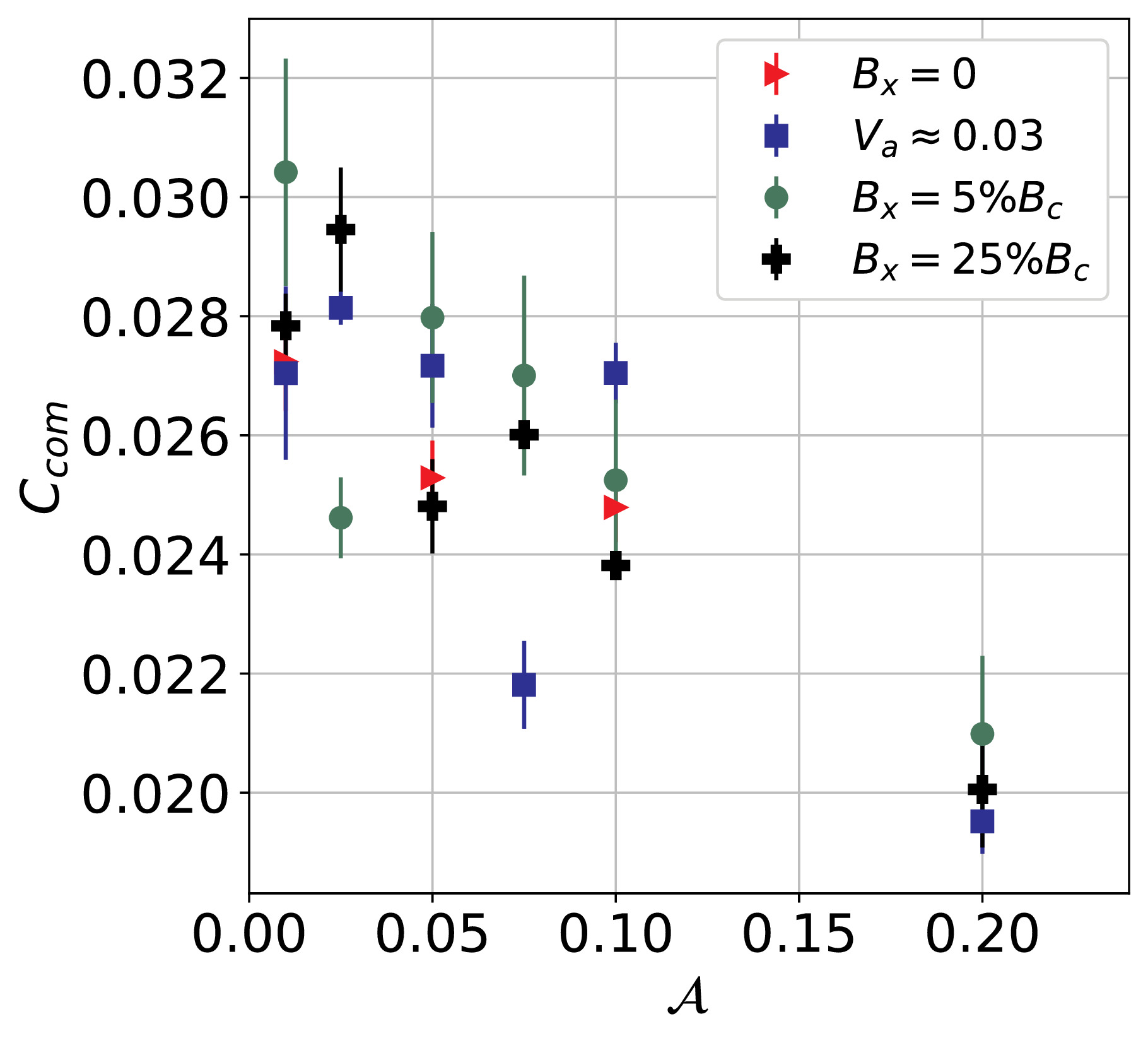}
    \caption{Variation of $C_{aniso}$, $C_{gr}$, and $C_{com}$ with Atwood number for different field cases.}
    \label{fig:coefficients_A}
\end{figure}

The $C_{aniso}$ which is the ratio of the homogeneous to the non-homogeneous directions respectively, is plotted in figure \ref{fig:coefficients_A}(left). $C_{aniso}$ shows distinct trends in the HD and MHD cases. While the $C_{aniso}$ increases from 0.45 to 0.6 in the former, in the latter it is approximately consant or has a marginal growth. While the weak field case has $C_{aniso} \approx 0.36$, the strong field case has $C_{aniso} \approx 0.41$. Different from the above two cases, the fixed Alfven velocity case shows a decreasing trend with $\mathcal{A}$. This is potentially due to the simultaneous change magnetic field strength (in terms of $\%B_c$) alongside $\mathcal{A}$. From \cite{KALLURI2025}, at $\mathcal{A} = 0.5$, $C_{aniso} \approx 0.58, 0.36, 0.35$ for the $B_x = 0, 5\%, 25\% B_c$ case. Similar values are achieved at $\mathcal{A} = 0.2$ in this study. Thus $C_{aniso}$ seem to saturate beyond $\mathcal{A} = 0.2$ for both HD and MRTI cases. Note that based on the $C_{aniso}$ definition, 2 correspond to perfect isotropy. So both the HD and MHD are far from isotropic state.

The coefficient $C_{gr}$ is plotted in figure \ref{fig:coefficients_A}(center) and does not show any particular trend with Atwood number. Considering the standard deviation, $C_{gr}$ for the HD, weak, and strong field cases seem to be approximately constant with Atwood number. From the present study in the Boussinesq limit, $C_{gr}$ appear to solely depend on magnetic field strength. Strong magnetic field cases have higher $C_{gr}$. But at large Atwood number, $C_{gr}$ seem to increase significantly beyond $\mathcal{A} = 0.2$ case \citep{KALLURI2025}. The constant Alfven velocity case shows a trend of decreasing $C_{gr}$ with $\mathcal{A}$ due to decreasing magnetic field strength as observed in \cite{KALLURI2025}.  

The coefficient $C_{com}$, plotted in figure \ref{fig:coefficients_A}(right), decreases with increasing Atwood number. This is true for the HD, weak, strong field and constant Alven velocity case. However in the large $\mathcal{A}$ case $C_{com}$ has a higher value of $0.038$ almost twice of the $\mathcal{A} = 0.2$ case. Nevertheless relative to other coefficients, $C_{com}$ magnitude is much small and hence it's variation is less influential for the $\alpha_{mhd}$.  

From the $\alpha_{mhd}$ formula, increasing $C_{diss}, C_{ep}$ with Atwood number should decrease $\alpha_{mhd}$ with $\mathcal{A}$. This is exactly the trend we observed in figure \ref{fig:alphamhd_A}, which tells that increasing dissipation and turbulent kinetic and magnetic energies with Atwood number are responsible for increasing non-linear growth constant. The $\alpha_{mhd}$ saturates at higher $\mathcal{A}$ despite the increasing $C_{diss}$, predominantly due to increase in $C_{gr}$ besides the marginal decrease in $C_{ep}$.


From the current study, we report that it is preferable to impose magnetic in terms of a fraction of critical magnetic field strength, instead of fixed Alfven velocity. This is because, in the latter case, both the Atwood number and imposed field in terms of critical magnetic field strength changes drastically, see table \ref{tab:simulations}. This leads to simultaneous influence from magnetic field and Atwood number, making it difficult to isolate the Atwood number effect.

\section{Conclusion} \label{sec:conclusion}

The magnetic Rayleigh-Taylor instability is a fundamental instability that develops in several astrophysical and laboratory systems, where high density fluid superimposed over a low density in the presence of gravitational and magnetic fields penetrate into each other. Owing to it's ubiquity it is expected to occur between fluids of different densities in each system. To understand how the RTI dynamics change with the density ratio we study the problem at six different density ratio ($\rho_h/\rho_l$) between $1.02$ to $1.50$, corresponding to Atwood number 0.01 to 0.2. 

We find that the mixing layer varies significantly with Atwood number in weak field cases with more small-scale structures at larger Atwood numbers. In strong field cases even large Atwood number cases exhibit only large-scale structures. The degree of mixing changes with magnetic field strength but not with Atwood number.

We find that the non-linear growth constant $\alpha_{mhd} \left( = (\partial_t h)^2/8 \mathcal{A} g h \right)$ decreases with Atwood number. HD RTI studies investigating Atwood number effect beyond the Boussinesq limit ($\mathcal{A} > 0.2$) report that the non-linear growth constant do not change significantly \cite{Zhou_Cabot_2019}. Our study, combined with results with \cite{KALLURI2025} also seem to agree with their claim. 

In the context of energy dynamics, we find that the energy dissipation, turbulent kinetic and magnetic energies (TKE, TME), energy partition between TME and TKE, increase with Atwood number. This is due to increasing small-scale structures that promote higher energy dissipation, higher TME due to magnetic field at wide range of scales. The enhanced TKE is due to higher GPE released in the larger Atwood number case. While both energy dissipation and total turbulent energy increase with Atwood number, since the former increases by many folds compared to the latter, energy dissipation coefficient increases with Atwood number. The energy partition coefficient which is relatively small at low Atwood number increases and them seemingly saturates at Atwood number close to $0.2$. The anisotropy and growth rate coefficients don't show much variation with Atwood number. From the $\alpha_{mhd}$ formula (equation \ref{eqn:h}), $\alpha_{mhd}$ should decreases with increase with increasing $C_{diss}, C_{ep}$. As expected $\alpha_{mhd}$ decreases with Atwood number, which makes us draw the conclusion that dissipation and energy partition are responsible for the $\alpha_{mhd}$ trend.

In this study, we limit to Boussinesq limit (low Atwood number). An more elaborate study expanding the a wider range of Atwood number is necessary to derive scaling laws. We study the dynamics imposing magnetic field in two forms, one at fixed Alfven velocity and at fixed proportion of critical magnetic field strength. From the analysis we conclude that the latter is a better strategy to understand the role of Atwood number. In the former, there is a simultaneous change in effective magnetic field strength (in terms of critical field strength) and Atwood making it difficult to extract the sole influence of Atwood number.

\section*{Acknowledgements}
For the purpose of open access, the author has applied a ‘Creative Commons Attribution (CC BY) license to any Author Accepted Manuscript version arising from this submission. The author would like to thank Prof. Andrew Hillier for his helpful discussions through the work. 

\vspace{-10pt}
\section*{Funding}
MTK is supported by the Engineering and Physical Sciences Research Council (EPSRC) Grant No. EP/W523859/1. The author acknowledge the use of resources provided by the Isambard 3 Tier-2 HPC Facility. Isambard 3 is hosted by the University of Bristol and operated by the GW4 Alliance (https://gw4.ac.uk) and is funded by UK Research and Innovation; and the Engineering and Physical Sciences Research Council [EP/X039137/1]. This work used the DiRAC Memory Intensive service (Cosma7) at Durham University, managed by the Institute for Computational Cosmology on behalf of the STFC DiRAC HPC Facility (www.dirac.ac.uk). The DiRAC service at Durham was funded by BEIS, UKRI and STFC capital funding, Durham University and STFC operations grants. DiRAC is part of the UKRI Digital Research Infrastructure capital grant ST/K00042X/1, STFC capital grant ST/K00087X/1, DiRAC Operations grant ST/K003267/1 and Durham University. DiRAC is part of the National E-Infrastructure. Part of data was post-processed on the S-CAPAD/DANTE platform, IPGP, France.

\vspace{-10pt}
\section*{Declaration of interests}
The authors report no conflict of interest.
\vspace{-10pt}
\section*{Data availability statement}
The data that support the findings of this study are available from the corresponding author upon reasonable request.

\printcredits

\bibliographystyle{abbrvnat}

\bibliography{cas-refs}

@inbook{Rayleigh_1883, place={Cambridge}, series={Cambridge Library Collection - Mathematics}, title={Investigation of the Character of the Equilibrium of an Incompressible Heavy Fluid of Variable Density}, volume={2}, DOI={10.1017/CBO9780511703973.023}, booktitle={Scientific Papers}, publisher={Cambridge University Press}, author={Rayleigh}, year={1883}, pages={200–207}, collection={Cambridge Library Collection - Mathematics}}

@article{Taylor1950,
author = {Taylor, Geoffrey Ingram },
title = {The instability of liquid surfaces when accelerated in a direction perpendicular to their planes. I},
journal = {Proceedings of the Royal Society of London. Series A. Mathematical and Physical Sciences},
volume = {201},
number = {1065},
pages = {192-196},
year = {1950},
doi = {10.1098/rspa.1950.0052},

URL = {https://royalsocietypublishing.org/doi/abs/10.1098/rspa.1950.0052},
eprint = {https://royalsocietypublishing.org/doi/pdf/10.1098/rspa.1950.0052}
}

@article{kruskal1954some,
  title={Some instabilities of a completely ionized plasma},
  author={Kruskal, Martin David and Schwarzschild, Martin},
  journal={Proceedings of the Royal Society of London. Series A. Mathematical and Physical Sciences},
  volume={223},
  number={1154},
  pages={348--360},
  year={1954},
  publisher={The Royal Society, London}
}

@BOOK{Chandrasekhar_1961,
       author = {{Chandrasekhar}, Subrahmanyan},
        title = "{Hydrodynamic and hydromagnetic stability}",
         year = 1961,
       adsurl = {https://ui.adsabs.harvard.edu/abs/1961hhs..book.....C},
        publisher={Oxford University Press}
}

@article{ristorcelli_clark_2004, title={Rayleigh–Taylor turbulence: self-similar analysis and direct numerical simulations}, volume={507}, DOI={10.1017/S0022112004008286}, journal={Journal of Fluid Mechanics}, publisher={Cambridge University Press}, author={Ristorcelli, J. R. and Clark, T. T.}, year={2004}, pages={213–253}}

@article{ZHOU2017_2,
title = {Rayleigh–Taylor and Richtmyer–Meshkov instability induced flow, turbulence, and mixing. II},
journal = {Physics Reports},
volume = {723-725},
pages = {1-160},
year = {2017},
note = {Rayleigh–Taylor and Richtmyer–Meshkov instability induced flow, turbulence, and mixing. II},
issn = {0370-1573},
doi = {https://doi.org/10.1016/j.physrep.2017.07.008},
url = {https://www.sciencedirect.com/science/article/pii/S0370157317302958},
author = {Ye Zhou}
}

@article{ZHOU2017_1,
title = {Rayleigh–Taylor and Richtmyer–Meshkov instability induced flow, turbulence, and mixing. I},
journal = {Physics Reports},
volume = {720-722},
pages = {1-136},
year = {2017},
note = {Rayleigh-Taylor and Richtmyer-Meshkov instability induced flow, turbulence, and mixing. I},
issn = {0370-1573},
doi = {https://doi.org/10.1016/j.physrep.2017.07.005},
url = {https://www.sciencedirect.com/science/article/pii/S0370157317302028},
author = {Ye Zhou}
}

@article{Morgan2017,
author = {Morgan, B. E. and Olson, B. J. and White, J. E. and McFarland, J. A.},
title = {Self-similarity of a Rayleigh–Taylor mixing layer at low Atwood number with a multimode initial perturbation},
journal = {Journal of Turbulence},
volume = {18},
number = {10},
pages = {973--999},
year = {2017},
publisher = {Taylor \& Francis},
doi = {10.1080/14685248.2017.1343477},
URL = { 
        https://doi.org/10.1080/14685248.2017.1343477
},
eprint = { 
        https://doi.org/10.1080/14685248.2017.1343477
}
}

@article{Zhou_Cabot_2019,
    author = {Zhou, Ye and Cabot, William H.},
    title = {Time-dependent study of anisotropy in Rayleigh-Taylor instability induced turbulent flows with a variety of density ratios},
    journal = {Physics of Fluids},
    volume = {31},
    number = {8},
    pages = {084106},
    year = {2019},
    month = {08},
    issn = {1070-6631},
    doi = {10.1063/1.5110914},
    url = {https://doi.org/10.1063/1.5110914},
}

@article{Dedalus2020,
  title = {Dedalus: A flexible framework for numerical simulations with spectral methods},
  author = {Burns, Keaton J. and Vasil, Geoffrey M. and Oishi, Jeffrey S. and Lecoanet, Daniel and Brown, Benjamin P.},
  journal = {Phys. Rev. Research},
  volume = {2},
  issue = {2},
  pages = {023068},
  numpages = {39},
  year = {2020},
  month = {Apr},
  publisher = {American Physical Society},
  doi = {10.1103/PhysRevResearch.2.023068},
  url = {https://link.aps.org/doi/10.1103/PhysRevResearch.2.023068}
}

@book{Zhou_2024, place={Cambridge}, title={Hydrodynamic Instabilities and Turbulence: Rayleigh–Taylor, Richtmyer–Meshkov, and Kelvin–Helmholtz Mixing}, publisher={Cambridge University Press}, author={Zhou, Ye}, year={2024}}

@article{Zhou2024,
   author = "Zhou, Ye and Sadler, James D. and Hurricane, Omar A.",
   title = "Instabilities and Mixing in Inertial Confinement Fusion",
   journal = "Annual Review of Fluid Mechanics",
   issn = "0066-4189",
   year = "2024",
   publisher = "Annual Reviews",
   url = "https://www.annualreviews.org/content/journals/10.1146/annurev-fluid-022824-110008",
   doi = "https://doi.org/10.1146/annurev-fluid-022824-110008"
}

@article{KALLURI2025,
title = {Self-similarity and growth of non-linear magnetic Rayleigh–Taylor instability — Role of the magnetic field strength},
journal = {Physica D: Nonlinear Phenomena},
volume = {483},
pages = {134924},
year = {2025},
issn = {0167-2789},
doi = {https://doi.org/10.1016/j.physd.2025.134924},
url = {https://www.sciencedirect.com/science/article/pii/S0167278925004014},
author = {Manohar Teja Kalluri and Andrew Hillier}
}

@misc{kalluri2026_2Dvs3D,
    author = {Kalluri, Manohar Teja and Hillier, Andrew},
    title = {Role of interchange and mixed modes in magnetic Rayleigh–Taylor instability dynamics: A 2D vs 3D study},
    journal = {Physics of Plasmas},
    volume = {33},
    number = {11},
    pages = {112102},
    year = {2026},
    month = {11},
    issn = {1070-664X},
    doi = {10.1063/5.0335643},
    url = {https://doi.org/10.1063/5.0335643},
}

\end{document}